\documentclass[journal]{IEEEtran}

\usepackage[T1]{fontenc}
\usepackage[utf8]{inputenc}
\usepackage{cite}
\usepackage{graphicx}
\usepackage{booktabs}
\usepackage{tikz}
\usepackage{balance}
\usepackage{cite}
\usepackage{amsmath,amssymb,amsfonts}
\usepackage{textcomp}
\usepackage{xcolor}
\usepackage{multirow}
\usepackage{array}
\usepackage{url}
\usepackage{balance}
\usepackage{enumitem}
\usepackage{makecell}

\usetikzlibrary{patterns.meta}

\tikzset{
  planH/.style={preaction={fill=black!85},
    pattern={Lines[angle=45,distance=2.3pt,line width=0.55pt]},pattern color=white},
  planM/.style={preaction={fill=black!40},
    pattern={Hatch[angle=45,distance=2.9pt,line width=0.4pt]},pattern color=black},
  planL/.style={preaction={fill=black!12},
    pattern={Dots[distance=2.3pt,radius=0.45pt]},pattern color=black},
  planN/.style={fill=white},
  planbox/.style={draw=black,line width=0.35pt},
  planlab/.style={font=\scriptsize,inner sep=0.8pt,fill=white,rounded corners=0.6pt}}
\newcommand{\planh}{3.2}
\newcommand{\planseg}[4]{%
  \pgfmathtruncatemacro{\plandraw}{#2>0}%
  \pgfmathtruncatemacro{\planlabel}{#2>=8}%
  \ifnum\plandraw=1
    \path[#4,planbox] (#1,#3) rectangle ++(#2,\planh);
    \ifnum\planlabel=1
      \node[planlab] at (#1+0.5*#2,#3+0.5*\planh) {#2};
    \fi
  \fi}
\newcommand{\planrow}[6]{%
  \node[anchor=east,font=\footnotesize,inner sep=0pt] at (-1.8,#1+0.5*\planh) {#6};
  \pgfmathsetmacro{\planxa}{#2}%
  \pgfmathsetmacro{\planxb}{#2+#3}%
  \pgfmathsetmacro{\planxc}{#2+#3+#4}%
  \planseg{0}{#2}{#1}{planH}%
  \planseg{\planxa}{#3}{#1}{planM}%
  \planseg{\planxb}{#4}{#1}{planL}%
  \planseg{\planxc}{#5}{#1}{planN}}
\newcommand{\plancall}[4]{%
  \draw[black,line width=0.3pt] (#1,#2+\planh) -- (#3,#2+\planh+0.9);
  \node[font=\scriptsize,inner sep=0.6pt,anchor=south] at (#3,#2+\planh+0.9) {#4};}
\newcommand{\planswatch}[1]{\tikz[baseline=0.1ex]\path[#1,planbox] (0,0) rectangle (4.4mm,2.3mm);}

\begin{document}

\title{\huge We Can't Checkpoint the World: Stream-Aware Hyperdimensional Inference for Intermittent Computing}

\author{Ali~Shafiee~Sarvestani, Sepehr~Tabrizchi, Hong~Ding, and~Arman~Roohi%
\vspace{-2em}
\thanks{The authors are with the Department of Electrical and Computer
Engineering, University of Illinois Chicago, Chicago, IL 60607 USA (e-mail:
ashaf25@uic.edu; stabr@uic.edu; hding22@uic.edu; aroohi@uic.edu).}}

\markboth{IEEE Embedded Systems Letters}%
{Shafiee Sarvestani \MakeLowercase{\textit{et al.}}: Stream-Aware Hyperdimensional Inference for Intermittent Computing}

\maketitle

\begin{abstract}
Batteryless devices that classify live sensor streams face a problem that
checkpointing alone cannot solve: observations missed while the device is off
can never be recovered. We present SHINE, a runtime that jointly adapts
sensing fidelity, observation duration, hyperdimensional-computing (HDC)
dimension, and persistence to the stored energy. SHINE fixes one operating
plan per input, extracts features without buffering raw data, runs HDC
inference in atomic 256-dimension blocks, and checkpoints only when the
protected progress is worth the write. We evaluate SHINE in trace-driven
simulation on PAMAP2 wearable-sensor streams and KTH action videos under
measurement-calibrated 915-MHz radio-frequency (RF) supplies. Under weak RF,
it improves published accuracy over Mementos and
Alpaca by 3.55--3.81 percentage points on PAMAP2 and 8.59--9.23 points on
KTH, at a publication rate within 3.2 points of theirs, and acquires 79.07\%
and 63.58\% of its planned input versus at most 14.68\% and 25.05\% for the
baselines.
Across all conditions, it reduces power failures and checkpoints per
powered minute by 76.9--97.5\% and 68.6--95.3\% relative to Mementos.
\end{abstract}


\section{Introduction and Related Work}
\IEEEPARstart{E}{nergy} harvesting lets embedded devices operate where
batteries or wired power are impractical, but a small storage capacitor and a
variable supply routinely cut execution short. Intermittent-computing systems
carry computation across such power failures: Mementos~\cite{mementos},
Hibernus~\cite{hibernus}, and Chinchilla~\cite{adaptive} checkpoint program
state, Alpaca~\cite{alpaca} makes tasks atomic, and Mayfly adds sensing time
and data expiration~\cite{timely}. For a device that classifies a \emph{live
stream}, however, such as a radio-frequency (RF)-powered wearable that
recognizes activities or a batteryless camera that recognizes actions,
preserving computation is only half of the problem: the
physical input keeps changing while the device is off, and restoring a
checkpoint cannot recover observations that were never acquired. A sampling
rate chosen for continuous power can drain the capacitor repeatedly and leave an incomplete observation.

Energy-adaptive inference addresses the computation side by trading accuracy
for finishing within the available energy~\cite{case}, for example by scaling
stochastic bit-stream precision~\cite{always} or selecting exit
points~\cite{rlsep}.
ePerceptive~\cite{eperceptive}, the closest system, selects the input
resolution and the exit of a multi-resolution, multi-exit neural network from
the capacitor's recharge time, resumes across power failures, and can
continue past an early result. It classifies single images or one-second audio clips on 50--100~mF of
storage; observation
duration and observations lost while the device is off are outside its
scope.
REAP switches among activity-recognition design points with different energy--accuracy tradeoffs~\cite{reap}.
Hyperdimensional computing (HDC) is well suited to such scaling: it
classifies with simple encoding and similarity operations on high-dimensional
vectors~\cite{hyperdimensional,efficient}, inference can stop once a decision
is sufficiently confident~\cite{Bitwise,Early}, or exclude unlikely classes early~\cite{earlyclass}, and HyperSense gates high-precision acquisition on low-precision
predictions~\cite{hypersense}. These HDC methods, however, do not
target execution across power failures.
EnergyHDC~\cite{energyhdc}, the closest HDC work, makes the HDC kernel
intermittent-safe through energy-proportional checkpointing, dimension-first
encoding, and offline dimension pruning, yet it starts from input vectors
that are already available. What remains open is a stream whose observation
outlasts one
capacitor charge: how densely and for how long to \emph{observe} it, and how
to couple that choice to the computation and persistence spent on it.

We present \textbf{SHINE} (\underline{S}treaming \underline{H}yperdimensional
\underline{In}ference for Intermittent \underline{E}xecution), a runtime that
coordinates sensing, feature extraction, HDC inference, and recovery from the
usable capacitor energy. It contributes 1)~\emph{operating
plans} that size the observation, in sampling rate and duration, together
with the HDC dimension, selected once per input and served by one model
trained across all plans; 2)~a bufferless frontend and
block-atomic HDC execution that tolerate a partial observation and keep the
persistent state compact, with progress-gated reactive checkpointing; and
3)~an end-to-end evaluation on
raw PAMAP2 wearable-sensor streams~\cite{pamap} and KTH action
videos~\cite{kth} under time-varying RF power that charges sensing,
computation, and persistence to one energy model.

\begin{figure*}[t]
\begin{minipage}[b]{\columnwidth}
  \centering
  \includegraphics[width=0.7\textwidth]{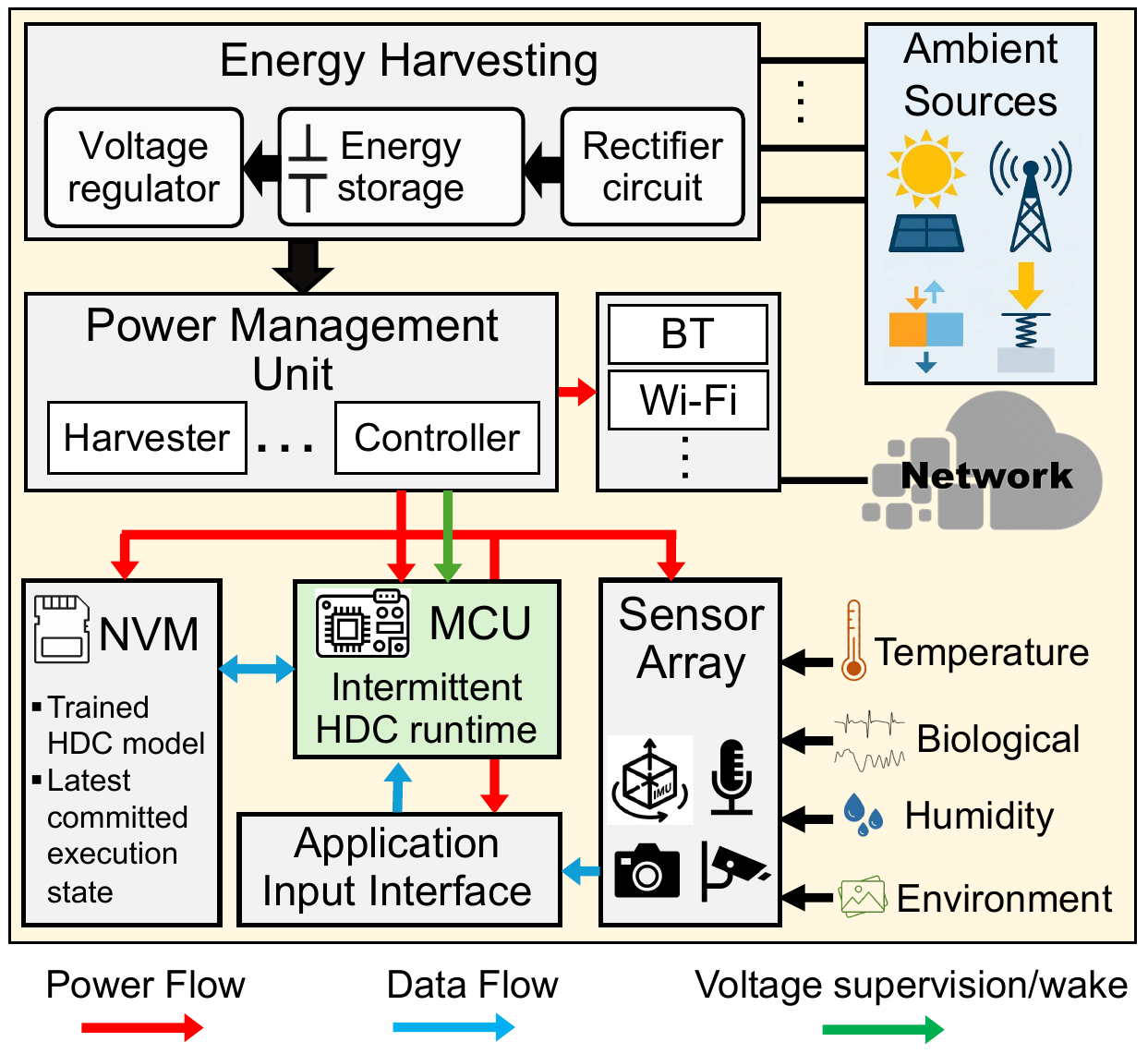}\vspace{-0.5em}
  \caption{Logical architecture of the SHINE sensing node.}
  \label{fig:arch}
\end{minipage}\hfill
\begin{minipage}[b]{\columnwidth}
  \centering
  \includegraphics[width=\textwidth]{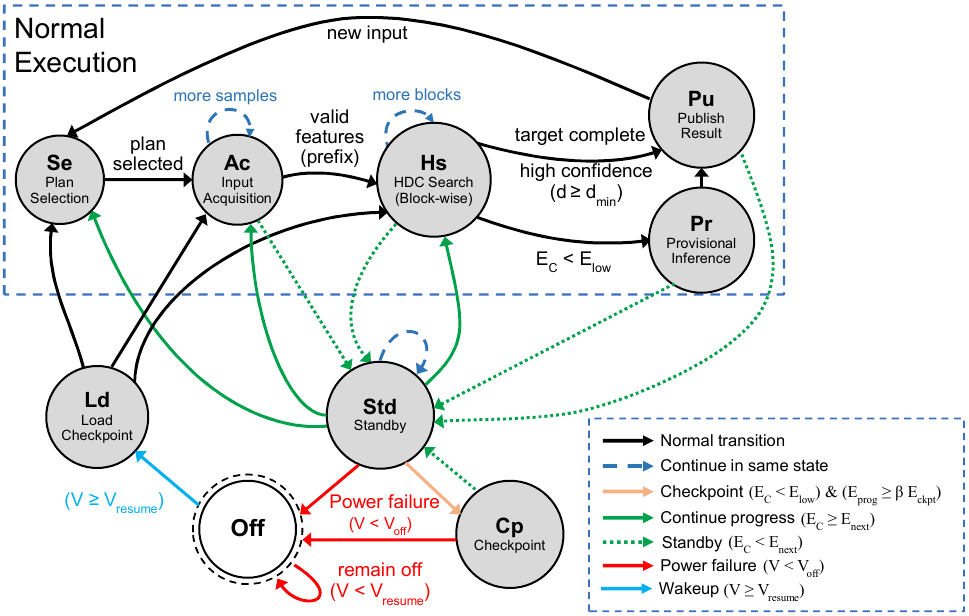}\vspace{-0.5em}
  \caption{Finite-state machine of the SHINE runtime.}
  \label{fig:fsm}
\end{minipage}
\vspace{-1.5em}
\end{figure*}

\section{SHINE Design}
\label{sec:design}
\subsection{Platform and Energy Model}
In the sensing node of Fig.~\ref{fig:arch}, a harvester and power-management
unit (PMU) charge the single storage capacitor $C$, which supplies the
microcontroller (MCU), its nonvolatile memory (NVM), and the sensors. A PMU
voltage supervisor halts execution when the capacitor voltage $V$ falls to
$V_{\mathrm{off}}$ and re-enables the MCU at $V_{\mathrm{resume}}>V_{\mathrm{off}}$.
Time across outages can be kept by an ultra-low-power real-time clock on a
dedicated capacitor, as in Mayfly~\cite{timely}. The runtime tracks the usable energy
above cutoff, $E_C=\tfrac{C}{2}(V^2-V_{\mathrm{off}}^2)$, which evolves over
an interval $\Delta t$ as
\begin{equation}
E_C \leftarrow \min\bigl\{E_{C,\max},\; E_C+E_h
  -E_{\mathrm{load}}-P_{\mathrm{leak}}\Delta t\bigr\}
\label{eq:energy}
\end{equation}
where $E_h=\eta\int_{t}^{t+\Delta t}P_h(\tau)\,d\tau$ is the energy harvested
from the received power $P_h$ at RF-to-stored-energy efficiency $\eta$,
$P_{\mathrm{leak}}$ is the leakage power,
$E_{C,\max}=\tfrac{C}{2}(V_{\max}^2-V_{\mathrm{off}}^2)$, and
$E_{\mathrm{load}}$ covers sensing, computation, memory accesses, checkpoint
and restore, boot, idle operation, and result publication.
SHINE thus follows the harvested-power trace rather than a fixed per-input energy budget.

\subsection{Energy-Aware Operating Plans}
At the start of each input, the runtime computes the usable fraction
$\rho=E_C/E_{C,\max}$ and selects an operating plan $\pi_w=(f_w,T_w,D_w)$:
the sensing fidelity (a sampling rate, frame rate, or image resolution), the
observation duration, and the target HDC dimension. Each plan has a minimum
$\rho$, and the highest-fidelity eligible plan is chosen. The plan then stays
fixed for the whole observation, so short-term supply fluctuations cannot
change how an input in progress is sampled. If inference must begin
before acquisition completes, features use the valid partial observation.

\subsection{Block-Atomic HDC Inference}
Features are standardized, clipped, and quantized into ordinal levels. SHINE
never materializes the full query hypervector: for each block of $B$
dimensions, it generates only that block's query bits from the item memory
(feature identities) and level memory (quantization levels), compares them
with the same dimensions of every class prototype,
updates per-class Hamming-distance accumulators, and discards the bits. Query
generation and all-class comparison form one atomic task, so a block is
either committed for every class or repeated after a failure. The mutable
state is the quantized levels, the partial distances, and the number of
completed dimensions $d$; the memories and prototypes stay immutable in NVM,
never checkpointed.
A query bit is the majority, over all features, of the XOR of the
feature's item bit and its level bit, and the class with the smallest
Hamming distance wins. Because all dimensions are statistically alike, the
distance over the first $d$ dimensions already ranks the classes, with an
uncertainty that shrinks as $d$ grows.

A prediction is produced in one of three ways. \emph{Target:} $d$ reaches
$D_w$. \emph{Confidence:} once $d\ge d_{\min}$, the search stops if the
normalized margin $m=(H_{(2)}-H_{(1)})/d$ between the two smallest partial
distances exceeds a threshold $\theta$. \emph{Provisional:} on entering the
low-energy region (Section~\ref{sec:ckpt}), the node may publish its current
best prediction before checkpointing if enough energy remains for the
required inference, publication, and state preservation. The provisional
result is saved with the checkpoint and may be replaced by a more complete
one if the same input is still active after recovery. If further
observations change the feature vector, the search restarts from $d=0$ at full cost, since the stored distances
belong to the earlier query.

\subsection{Reactive, Progress-Aware Checkpointing}
\label{sec:ckpt}
Checkpointing is reactive rather than periodic. The low-energy region is
$E_C<E_{\mathrm{low}}=\alpha(E_{\mathrm{task}}^{\mathrm{wc}}
+E_{\mathrm{ckpt}}+E_{\mathrm{pub}})$, where
$E_{\mathrm{task}}^{\mathrm{wc}}$ is a statically bounded worst-case
atomic-task energy, $E_{\mathrm{ckpt}}$ and $E_{\mathrm{pub}}$ are the
checkpoint and publication energies, and $\alpha$ is a safety factor.
There, the runtime commits a dirty state only when the useful energy
$E_{\mathrm{prog}}$ invested since the last checkpoint satisfies
$E_{\mathrm{prog}}\ge\beta E_{\mathrm{ckpt}}$, so that persistence does not
cost more than the work it protects.
A new prediction bypasses this test because externally visible progress should be preserved.
If the next atomic task, of energy $E_{\mathrm{next}}$, is unaffordable
($E_C<E_{\mathrm{next}}$), the node waits in Standby rather than start work
that it cannot finish.
All of these energies are constants profiled offline per task type; at run
time the MCU only reads the capacitor voltage and compares.
After a power
failure, the MCU restores the latest valid checkpoint and returns to the
interrupted state (Fig.~\ref{fig:fsm}); missed samples or frames are lost. If
the window has expired, sensing is not resumed: the node finishes the pending
search or infers from the remaining valid feature state, closing the input
only if no valid state or checkpoint exists.

\subsection{Bufferless Multi-Fidelity Frontend}
An application supplies only a plan table and a feature adapter, which
updates a compact feature state per captured sample or frame and materializes
a feature vector at any valid observation boundary. Raw input is never stored,
so memory depends on the
feature state, not on the observation length.

\textit{PAMAP2:} Running statistics over three nine-axis inertial
measurement units (IMUs) and a heart-rate stream yield 75 features: per-axis means and standard
deviations, three-axis magnitudes, statistics of causally low-pass-filtered
acceleration, and three heart-rate features.

\textit{KTH:} Each sampled $160\times120$ grayscale frame is reduced to
intensity and gradient summaries over an $8\times6$ grid of regions and then
discarded; motion is measured against the previous frame's summary, the only history retained. The regional changes yield 19 features that
describe the location, spread, strength, and direction of motion, active-region changes, and periodicity at 0.4, 0.8, and 1.2~Hz, without optical
flow.
The frontend favors body-motion dynamics over appearance,
which tolerates low frame rates.

\textit{Training:} The same frontend generates one feature view per
supported sampling rate and observation length for every training input. All
views are quantized into 21 ordinal levels and contribute to a single model
with shared item and level memories and one prototype per class, so the
runtime changes fidelity, duration, and dimension without switching models.

\section{Evaluation}
\subsection{Setup}
\subsubsection{Simulator and Parameters}
An event-driven simulator with a 10-ms power-update step models sensing,
feature extraction, HDC inference, checkpoint, restore, and reboot. The
capacitor has $C=1$~mF, $V_{\max}=3.3$~V, $V_{\mathrm{off}}=1.8$~V,
$V_{\mathrm{resume}}=2.15$~V, and an initial voltage of 2.6~V. Compute and
memory costs follow the TI MSP430FR5969 with its on-chip SRAM and
ferroelectric RAM (FRAM).
Alpaca~\cite{alpaca} and ePerceptive~\cite{eperceptive} were evaluated on
this MCU family.
Sensing costs follow the LSM6DSO32, BMM350, and MAX30003 for PAMAP2 and the
HM01B0 grayscale imager for KTH, whose frame-rate-dependent energy we
estimate from its documented active and standby operating points. SHINE uses
$B=256$, $d_{\min}=1024$, $\theta=0.05$, $\alpha=2$, $\beta=1$, and minimum
$\rho$ of $0.65$, $0.40$, and $0.20$ for the High, Medium, and Low plans
(Minimal otherwise). These thresholds are configurable hyperparameters, fixed
across both workloads and RF conditions.

\begin{table}[t]
\centering
\caption{Operating Plans and Their Continuous-Power Accuracy}
\vspace{-0.75em}
\label{tab:plans}
\footnotesize
\setlength{\tabcolsep}{3.1pt}
\begin{tabular}{@{}lccccccc@{}}
\toprule
 & \multicolumn{4}{c}{PAMAP2} & \multicolumn{3}{c}{KTH ($T_w$ = full clip)} \\
\cmidrule(lr){2-5}\cmidrule(l){6-8}
Plan & $f_w$\,(Hz) & $T_w$\,(s) & $D_w$ & Acc.\,(\%) & $f_w$\,(fps) & $D_w$ & Acc.\,(\%) \\
\midrule
High    & 100  & 2.0 & 2048 & 94.5 & 12.50 & 2048 & 73.2 \\
Medium  & 50   & 1.5 & 1536 & 94.3 & 8.33  & 1792 & 70.7 \\
Low     & 25   & 1.0 & 1024 & 94.1 & 5.00  & 1280 & 66.2 \\
Minimal & 12.5 & 0.5 & 512  & 92.3 & 3.57  & 1024 & 62.1 \\
\bottomrule
\end{tabular}
\vspace{-1em}
\end{table}

\subsubsection{Workloads}
PAMAP2~\cite{pamap} and KTH~\cite{kth} provide raw, time-ordered inputs, so
that physical sampling, feature extraction, and inference can be charged
together (plans in Table~\ref{tab:plans}). PAMAP2 uses six
leave-one-subject-out folds over five activities, with 4,186 unique test
windows in total; each fold is replayed against six 30-min segments of each
RF trace until its windows are exhausted. KTH uses a subject-disjoint,
six-class test set of 863 clips replayed across each 3-h trace.

\subsubsection{RF Supply}
Two measurement-calibrated, semi-synthetic 3-h traces are built from
published 915-MHz wearable energy-harvesting
measurements~\cite{rfpower,textile}. Received power follows
$P_h(r)=3.509/r^2$~mW, where the source distance $r$ (in meters) follows
smooth waypoint trajectories with pauses, generated from scaled
$\mathrm{Beta}(3,4)$ over 1--1.8~m (Strong) or $\mathrm{Beta}(2,5)$ over
1--4.2~m (Weak). With $\eta=0.455$~\cite{textile}, the mean stored power is about 0.911 and
0.505~mW.

\subsubsection{Baselines}
Three baselines always run the High plan, since plan selection is SHINE's
contribution rather than a capability of Mementos or Alpaca.
\emph{Continuous} has no persistence, so interrupted work restarts when power returns.
\emph{Mementos}~\cite{mementos} is given a checkpoint opportunity after every
acquired sample or frame and every 256-D block, with the same
hardware-assisted voltage monitoring as SHINE. \emph{Alpaca}~\cite{alpaca}
follows its privatization-and-commit semantics with fine-grained tasks for
acquisition, feature processing, HDC blocks, prediction, and publication.
Both mappings are chosen to favor each method's own execution policy. All
systems share the RF and input schedule, device and energy model, bufferless
frontend, block size, publication rule, and multi-fidelity model, so a
baseline may publish from an incomplete High observation; only SHINE selects
plans, publishes provisional results, and gates checkpoints on progress.

\subsubsection{Metrics}
\emph{Publication rate} is the fraction of windows or actions with a published prediction, and \emph{published accuracy} is the
accuracy over those predictions. \emph{Planned-input completion} is the
fraction of the samples or frames scheduled by the selected plan that are
acquired, and \emph{powered-time fraction} is the share of the evaluation
interval with the node powered.

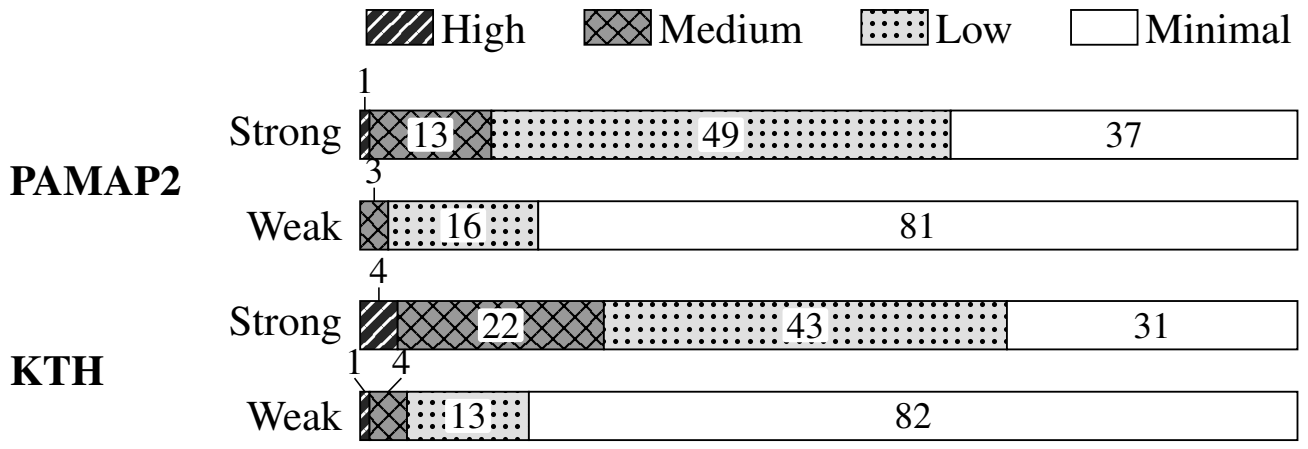
\begin{figure}[t]
\centering
\begin{tikzpicture}[x=0.62mm,y=1mm]
  \node[anchor=south,font=\footnotesize,inner sep=0pt] at (50,25.6)
    {\planswatch{planH}\,High\quad\ \planswatch{planM}\,Medium\quad\
     \planswatch{planL}\,Low\quad\ \planswatch{planN}\,Minimal};

  \planrow{18.6}{1}{13}{49}{37}{Strong}
  \planrow{12.6}{0}{3}{16}{81}{Weak}      
  \planrow{6.0}{4}{22}{43}{31}{Strong}
  \planrow{0}{1}{4}{13}{82}{Weak}

  \plancall{0.5}{18.6}{0.5}{1}
  \plancall{1.5}{12.6}{1.5}{3}
  \plancall{2}{6.0}{2}{4}
  \plancall{0.5}{0}{-0.6}{1}
  \plancall{3}{0}{4.4}{4}
  \node[anchor=west,font=\footnotesize\bfseries,inner sep=0pt] at (-37.5,17.2) {PAMAP2};
  \node[anchor=west,font=\footnotesize\bfseries,inner sep=0pt] at (-37.5,4.6) {KTH};
\end{tikzpicture}
\vspace{-0.5em}
\caption{Share of inputs (\%) for which SHINE selects each operating plan
under Strong and Weak RF.}
\label{fig:plans}
\vspace{-1em}
\end{figure}

\begin{table*}[t]
\centering
\caption{End-to-End Results Under Strong and Weak RF (Best Value per Workload and RF Condition in Bold)}
\vspace{-0.75em}
\label{tab:results}
\footnotesize
\setlength{\tabcolsep}{4.2pt}
\begin{tabular}{@{}llrrrrrr@{\hspace{1.6em}}rrrrrr@{}}
\toprule
 & & \multicolumn{6}{c}{PAMAP2} & \multicolumn{6}{c}{KTH} \\
\cmidrule(r){3-8}\cmidrule(l){9-14}
 & & Pub. & Pub. & Input & Powered & Failures & Ckpts. & Pub. & Pub. & Input & Powered & Failures & Ckpts. \\
RF & System & acc. & rate & compl. & time & /min & /min & acc. & rate & compl. & time & /min & /min \\
\midrule
Strong & SHINE (ours) & \textbf{93.29} & \textbf{100.00} & \textbf{94.50} & \textbf{78.57} & \textbf{19.04} & \textbf{106.45}
       & \textbf{62.83} & \textbf{100.00} & \textbf{91.19} & \textbf{97.17} & \textbf{1.99} & \textbf{15.69} \\
 & Mementos~\cite{mementos} & 93.08 & \textbf{100.00} & 25.24 & 28.17 & 196.97 & 656.49
       & 52.57 & 99.97 & 43.96 & 48.24 & 80.92 & 331.97 \\
 & Alpaca~\cite{alpaca} & 92.80 & \textbf{100.00} & 24.96 & 27.16 & 207.37 & --
       & 53.80 & 99.97 & 45.03 & 46.74 & 86.12 & -- \\
 & Continuous & 77.73 & 24.60 & 26.00 & 27.81 & 200.53 & --
       & 32.53 & 39.60 & 44.90 & 48.50 & 79.99 & -- \\
\midrule
Weak & SHINE (ours) & \textbf{91.68} & 90.46 & \textbf{79.07} & \textbf{40.38} & \textbf{50.83} & \textbf{203.59}
       & \textbf{47.38} & 92.91 & \textbf{63.58} & \textbf{67.88} & \textbf{13.23} & \textbf{50.43} \\
 & Mementos~\cite{mementos} & 87.87 & 91.08 & 13.64 & 15.93 & 219.66 & 647.67
       & 38.79 & 95.82 & 24.47 & 27.33 & 104.55 & 330.53 \\
 & Alpaca~\cite{alpaca} & 88.13 & \textbf{91.61} & 14.68 & 15.58 & 226.15 & --
       & 38.15 & \textbf{96.09} & 25.05 & 26.55 & 109.30 & -- \\
 & Continuous & 76.53 & 13.97 & 14.44 & 15.56 & 226.17 & --
       & 27.61 & 21.34 & 25.02 & 27.19 & 105.17 & -- \\
\bottomrule
\end{tabular}

\vspace{2pt}
{\scriptsize All values in \% except failures and checkpoints (per powered
minute). Alpaca commits tasks instead of checkpointing; Continuous has no
persistence.\par}
\vspace{-1em}
\end{table*}

\subsection{Results}
\subsubsection{Plan Selection and Input Completion}

On continuous power (Table~\ref{tab:plans}), PAMAP2 loses only 2.2 points from
High to Minimal, whereas KTH loses 11.1. Under Strong RF, SHINE relies mainly
on the Low and Minimal plans (Fig.~\ref{fig:plans}) and selects High for at
most 4\% of inputs; under Weak RF, the Minimal plan serves 81\% of PAMAP2 and
82\% of KTH inputs. These smaller requests are mostly acquired
(Table~\ref{tab:results}): SHINE completes
91.19--94.50\% of its planned input under Strong RF and 63.58--79.07\% under
Weak RF, whereas the baselines complete at most 45.03\% and 25.05\% of their
denser High schedules, because they begin every input at full fidelity and
then lose samples or frames at arbitrary positions.

\subsubsection{Prediction Quality}
A high publication rate does not imply a complete observation: Mementos and
Alpaca publish for nearly every input even after missing most of their
scheduled samples. On PAMAP2, the three intermittent systems lie within 0.5 points of one
another under Strong RF; under Weak RF, SHINE reaches 91.68\%, 3.81 and 3.55
points above Mementos and Alpaca, with a publication rate 0.62--1.15 points lower. The gap
is larger on KTH, where missing and irregularly spaced frames directly
distort the temporal motion features: SHINE gains 10.26 and 9.03 points under
Strong RF at essentially the same publication rate, and 8.59 and 9.23 points
under Weak RF with a rate 2.91--3.18 points lower.
With unpublished inputs counted as errors, SHINE retains the highest
end-to-end accuracy under Weak RF: 82.9\% and 44.0\% on PAMAP2 and KTH, versus at most 80.7\% and 37.2\%.
These gains hold although SHINE mostly runs plans that are
less accurate on continuous power than the baselines' High plan.
Confidence-based termination matters little: it applies only to plans
with $D_w>d_{\min}$, stops 22.3\% (Strong) and 19.2\% (Weak) of those PAMAP2
executions, and never triggers on KTH.

\subsubsection{Availability and Persistence Overhead}

SHINE remains powered for 78.57\% and 40.38\% of the PAMAP2 interval under
Strong and Weak RF and for 97.17\% and 67.88\% on KTH, which is 2.0--2.8
times the best baseline in each case. Mementos and Alpaca preserve progress
but do not reduce demand, so they fail about as often as Continuous. SHINE
reduces demand first and persists second. A node neither fails nor
checkpoints while it is off, so we normalize both by powered time
(Table~\ref{tab:results}): SHINE fails 76.9--97.5\% less often than Mementos
and checkpoints 68.6--95.3\% less often.
In absolute counts over equal elapsed time, it incurs
41.4--95.0\% fewer power failures and 20.3--90.5\% fewer checkpoints.
Fewer power cycles and NVM writes also ease hardware aging~\cite{react}.

\section{Conclusion}
SHINE treats intermittent inference on a live stream as a joint sensing,
computation, and persistence problem.
Sizing each observation to the stored energy lets it acquire most of the input it plans, stay powered longer, and publish more accurate predictions than persistence-only baselines with a fixed sensing configuration.
For streams that cannot be replayed, deciding
how much input to request matters as much as protecting the computation
performed on it.
Our results are simulation-based; validation on hardware is future work.

\section*{Acknowledgment}
This work is supported in part by the National Science Foundation under Grant No. 2504839, 2448133, and 2447566.

\balance
\bibliographystyle{IEEEtran}
\bibliography{Ref}

\end{document}